\documentclass
[%
reprint,
superscriptaddress,
showpacs,
amsmath,amssymb,
aps,
pre,
floatfix,
]
{revtex4-2}

\usepackage{xcolor}
\usepackage[utf8]{inputenc}
\usepackage[english]{babel}
\usepackage{graphicx}
\usepackage{comment}
\usepackage{siunitx}
\usepackage{multirow}
\usepackage{booktabs}
\usepackage[hidelinks]{hyperref}
\usepackage{lipsum}

\begin{document}
\title{Dynamics of spatially-embedded neuronal networks with distant-dependent synaptic delays}

\author{Cristina Masoller}%
\affiliation{Department of Physics, Universitat Politecnica de Catalunya, 08222, Terrassa, Barcelona, Spain}

\author{J. Soriano}
\affiliation{Departament de Física de la Matèria Condensada, University of Barcelona, Barcelona 08028, Spain}
\affiliation{University of Barcelona Institute of Complex Systems (UBICS), Barcelona 08028, Spain}
\author{Bruno R. R. Boaretto}
\email{bruno.boaretto@unifesp.br}
\affiliation{Institute of Science and Technology, Universidade Federal de S\~ao Paulo, 12247-014, S\~ao Jos\'e dos Campos, S\~ao Paulo, Brazil}

\begin{abstract}

Understanding the role of synaptic delays and spatial embedding in the dynamics of neural networks is crucial for advancing neuroscience applications. Here, we study how transmission delays and connectivity are linked by the geometry of a neuronal culture. We model a two-dimensional network of Hodgkin–Huxley neurons to represent the spatially-embedded planar geometry of an {\em in vitro} culture. We find that the collective dynamics depends on the synaptic coupling strength, the spatial extent of the network and the timescale of signal propagation. The results reveal distinct dynamical regimes, including highly synchronized activity and locally structured but globally incoherent dynamics. In particular, distance-dependent phase correlations unveil spatial organization that is not detected by the global Kuramoto order parameter. By systematically varying the coupling strength and propagation velocity, we identify two characteristic velocities, $v^*$ and $v^\dagger$, associated with the emergence and persistence of synchronization. Taken together, our results highlight the importance of explicitly incorporating spatial embedding and distance-dependent transmission delays when investigating collective dynamics of neural networks.

\end{abstract}

\maketitle

\section{Introduction}

In both biological networks and numerical models, collective neuronal activity emerges from the interactions between excitable cells embedded in  spatially structured networks~\cite{kandel1991principles,kulkarni2025toward}. The observed dynamics depend  on several interacting factors, including intrinsic neuronal properties, external stimuli, noise intensity, the type and strength of neural connections and network topology~\cite{singer_stimulus_cat_1989,functional_networks_nature_2004,pulsed_coupling_prl_2005,entrained_rhythmic_memory_nature_2008,boaretto2018neuron,boaretto2021role,boaretto2021bistability,magnasco_chaos_2018,masoller_linear_chain,multiplex_csf_2021, boaretto_2025, boaretto_2026}. For the case of biological networks, these factors are further coupled to the spatial organization of neurons and the finite time required for signals to propagate between connected cells. Because axonal conduction times depend, among other factors, on the physical distance between neurons, spatial embedding introduces heterogeneity in transmission delays that may shape collective activity~\cite{tang2011synchronization,zhu2016effects}. Understanding how these structural, dynamical, and temporal factors interact is therefore essential for characterizing the emergence of two prominent collective phenomena in neuronal systems, namely spatiotemporal activity patterns and synchronization.

Spatial organization accounts for the arrangement of neurons in a physical space and the constraints that this arrangement places on their connectivity, most notably metabolic cost~\cite{bullmore2012economy}. In the cerebral cortex, neurons are organized into layers and, in some regions, columns. This architecture supports specialized processing within local circuits and allows different layers to contribute to distinct aspects of that processing, but at the cost of limited spatial reach~\cite{Douglas2004,shipp2007structure,miyashita2022operating}. In dissociated neuronal cultures, by contrast, their growth is often restricted to planar substrates and therefore neurons tend to connect with nearby cells~\cite{Priscila2022,soriano2023neuronal}. In both biological systems, the resulting balance between local and long-range connections shapes how activity propagates and may constrain the repertoire of functional states. Thus, the architecture of biological neuronal networks  reflects a trade-off between the functional benefits of long-range communication and the costs of wiring across a physical space.

Signal propagation and time delays account for the finite time required for an action potential to travel along an axon and elicit a postsynaptic response. More generally, finite transmission and processing times introduce delays into interactions and feedback loops across a wide range of natural and artificial systems, where they can substantially alter the dynamics~\cite{Atay_book,Gros_phys_rep_2019}. Time-delay systems (TDSs) are commonly described by delay differential equations (DDEs), in which the evolution of a system depends on its present state and on past states evaluated at one or more earlier times~\cite{Erneux}. In neuronal networks, time-delayed interactions can modify stability and give rise to diverse collective regimes, including coherent firing, irregular spiking activity, and transitions between distinct dynamical states~\cite{ring_with_delay_PhysicaD_2003,delay_enhanced_synch_prl_2004,delay_small_world_prl_2004,Gong_prl_2007,distributed_delays_2008,Prasad_2011,Tass_chaos_2018,Khoshkhou_frontiers_2019,Schoell_2019,chalk_pnas_2024,Coombes_2026}. The resulting behavior depends on the interplay between neuronal dynamics, coupling architecture, and the characteristics of the delays. In spatially embedded networks, in particular, delays may vary systematically with inter-neuronal distance, linking the temporal structure of interactions directly to network geometry. This raises the question of how spatial extent and distance-dependent transmission delays jointly shape synchronization and spatiotemporal organization.

The consequences of delays depend not only on their magnitude but also on how they are distributed across a network. In spatially extended neuronal systems, transmission delays can vary with the distance between connected neurons, thereby introducing heterogeneous temporal interactions that are directly linked to network geometry. Tang et al. demonstrated that distance-dependent delays can disrupt synchronization in a two-dimensional network of Hindmarsh--Rose neurons, while complete and intermittent synchronization remain possible for particular parameter combinations~\cite{tang2011synchronization}. Distance-dependent delays have also been investigated in small-world neuronal networks, where they influence the collective dynamics of coupled neurons~\cite{zhu2016effects}. Furthermore, studies of spatially organized neuronal networks have shown that the arrangement of neuronal clusters can affect the preservation of synchronization in the presence of distance-dependent delays~\cite{tumulty2020columnar}. Related work on nonlinear oscillator networks has established connections between distance-dependent transmission times and the emergence of specific spatiotemporal patterns~\cite{budzinski2023analytical}. These results demonstrate that spatial embedding and transmission delays must be considered together when investigating the collective behavior of neuronal populations.

In biological systems, transmission delays may vary with neuronal activity and physiological state. For example, conduction delays can depend on the recent activity history of an axon, while changes in myelination can modify conduction velocity and thereby influence the temporal coordination of neuronal activity~\cite{zhang2017ionic,pajevic2014role}. The physiological relevance of these mechanisms is illustrated by neurological disorders such as multiple sclerosis, in which myelin damage can slow axonal conduction and alter signal transmission times across brain networks~\cite{sorrentino2022whole}. These observations motivate investigating how variations in propagation velocity affect collective neuronal dynamics.

In the present study we want to investigate how the spatial extent of a neuronal population influences the conditions for the emergence and persistence of synchronization. Increasing the physical size of a network changes the range of possible inter-neuronal distances and, for a given propagation velocity, increases the associated transmission delays. These changes may affect the phase relationships among neurons and alter the parameter region in which synchronized activity can be sustained. Moreover, the onset of synchronization and its persistence as coupling strength increases are distinct dynamical properties and need not respond identically to changes in propagation velocity or network size. Examining both properties within the same spatially embedded network can therefore provide a more detailed characterization of the relationship between geometry, transmission delays, and collective neuronal dynamics. For that, here we investigate these questions using spatially embedded networks of Hodgkin--Huxley neurons~\cite{hodgkin1952quantitative}, with connectivity generated from a geometrical model of axonal and dendritic processes. 

Our results reveal how the propagation velocity associated with the emergence and persistence of synchronization depends on the spatial extent of the neuronal network. By comparing networks of different sizes, we characterize how the interplay between spatial geometry and distance-dependent transmission delays shapes the synchronization landscape. The distance-resolved phase correlations additionally reveal distinct spatial organizations associated with different dynamical regimes. Together, these findings provide insight into how spatial extent and finite signal transmission times influence collective dynamics in spatially embedded networks of excitable neurons.

\section{Methods}

In the present study we focus on spatially dependent delays, assuming a fixed propagation velocity and defining the delay associated with each connection as the Euclidean distance between the connected neurons divided by this velocity. Treating propagation velocity as a control parameter allows us to systematically investigate how changes in signal transmission speed, together with the spatial extent of the network, influence the emergence and persistence of synchronization.

Neurons are randomly distributed within a two-dimensional circular domain representing a neuronal culture, and directed connections are determined by the geometrical interactions between axonal and dendritic processes. The transmission delay associated with each connection is proportional to the Euclidean distance between the corresponding neurons, with the proportionality determined by a fixed propagation velocity. We consider networks of different spatial sizes while maintaining approximately constant neuronal surface density, and systematically vary the synaptic coupling strength and propagation velocity to investigate how these parameters jointly affect collective synchronization. To characterize the network dynamics, we combine the global Kuramoto order parameter with a distance-dependent pairwise phase-correlation function. The former quantifies the overall degree of phase coherence across the neuronal population, whereas the latter describes how phase relationships depend on the spatial separation between neurons. This complementary characterization allows us to distinguish globally synchronized states from regimes with spatially structured activity that may not be adequately described by a global synchronization measure alone. We further distinguish the first appearance of synchronization from the parameter range over which synchronization persists as the coupling strength increases.

\begin{figure*} 
    \centering
    \includegraphics[width=.9\linewidth]{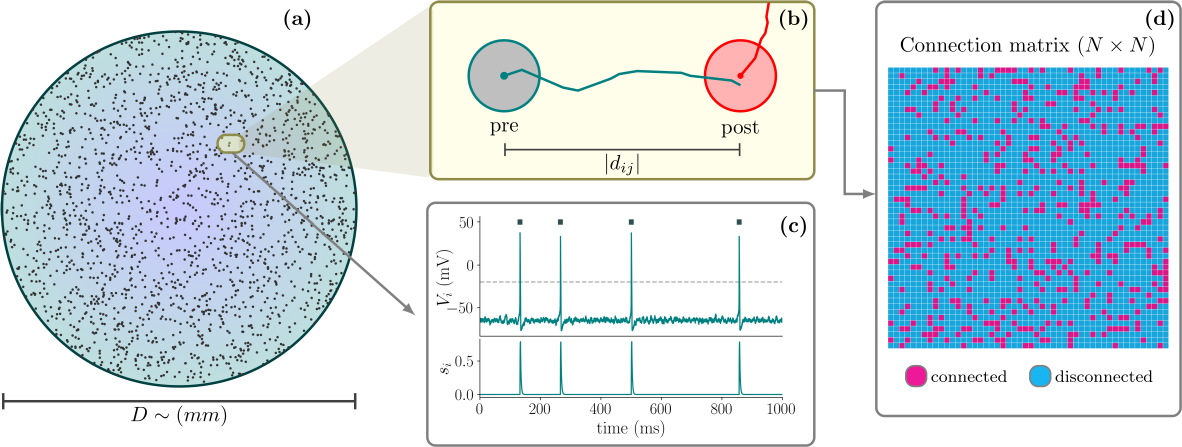}
\caption{Schematic representation of the spatially embedded neuronal system. (a) Neurons randomly distributed within a circular region of diameter $D$. (b) Illustration of a presynaptic neuron connected to a postsynaptic neuron separated by a distance $d_{ij}$ that generates a connection delay $\tau_{ij}=d_{ij}/v$, where $v$ is the is speed of signal propagation. (c) Representative dynamics of the membrane potential, $V_i(t)$, and corresponding spike indicator, $s_i(t)$, of the $i$th neuron described by the Hodgkin--Huxley model (see Sec.~\ref{sec:neuronal_dynamicas} for details). (d) Adjacency matrix constructed from the spatial distribution of neurons according to the procedure described in Sec.~\ref{sec:spatial_embedding}. The color code represents 0 (blue) and 1 (red): $A_{ji} = 1$ when there is 
a connection from presynaptic neuron $i$ to postsynaptic neuron $j$ and $A_{ji} = 0$ otherwise.}
    \label{fig:spatial_embedding}
\end{figure*}

\subsection{Spatial embedding and network architecture}
\label{sec:spatial_embedding}

The model neuronal network that we consider is embedded in a two-dimensional circular domain of diameter $D$, representing the spatial extent of a biological {\em neuronal culture}. The spatial embedding procedure adopted here is based on an approach developed empirically from experiments on neuronal cultures and adapted from Ref.~\cite{orlandi2013noise}.

First, each neuron is assigned a unique index $i=1,\ldots,N$ and a spatial position $\mathbf{r}_i=(x_i,y_i)$ within the circular domain. Neuronal positions are randomly sampled in the enclosing square and accepted only if they lie inside the circular boundary and satisfy a minimum center-to-center distance equal to the neuronal soma diameter, $d_{\mathrm{neuron}}=15\,\mu\mathrm{m}$, thereby preventing overlap between neuronal somata. This procedure mimics the spatial arrangement of neurons observed in experiments~\cite{orlandi2013noise,tibau2018neuronal} and generates a population of $N$ neurons within a circular domain of diameter $D$, as illustrated in Fig.~\ref{fig:spatial_embedding}\textbf{(a)}.

The network architecture is constructed from the spatial arrangement of neuronal somata, axons, and dendritic trees. Each neuron is assigned a dendritic diameter drawn from a normal distribution with mean $0.3,\mathrm{mm}$ and standard deviation $0.04,\mathrm{mm}$. Its dendritic tree is approximated by a circular region centered at the neuronal position, with radius equal to half the sampled dendritic diameter. Axonal trajectories are generated independently for each neuron to construct potential synaptic connections. The initial axonal direction is chosen randomly, and the trajectory grows through successive segments of fixed length $\Delta \ell=0.01\,\mathrm{mm}$, with angular increments drawn from a normal distribution with zero mean and standard deviation $\sigma_\theta=0.1$. The total axonal length is sampled from a Rayleigh distribution with scale parameter $\sigma_\ell=0.9\,\mathrm{mm}$. When an axonal trajectory reaches the boundary of the circular domain, its direction is reflected to keep it within the embedded region. 

Finally, synaptic connections are determined by geometrical intersections between axonal trajectories and dendritic regions. Specifically, and following Ref.~\cite{orlandi2013noise} a directed connection from neuron $i$ (presynaptic) to neuron $j$ (postsynaptic) is established with a probability of 10\% when the trajectory of axon $i$ intersects the dendritic region of neuron $j$, provided that $i\neq j$ [Fig.~\ref{fig:spatial_embedding}\textbf{(b)}]. The resulting directed network is represented by an asymmetric adjacency matrix $\mathbf{A}$, whose elements are defined as $A_{ji}=1$ when a connection from neuron $i$ to neuron $j$ exists and $A_{ji}=0$ otherwise [Fig.~\ref{fig:spatial_embedding}\textbf{(d)}]. Thus, the rows and columns of $\mathbf{A}$ correspond to postsynaptic and presynaptic neurons, respectively. This construction provides a spatially embedded network in which neuronal connectivity emerges from the geometry of axonal and dendritic structures rather than being assigned independently of spatial position. The resulting adjacency matrix defines the network architecture used to simulate neuronal dynamics, while the fixed neuronal positions are subsequently used to assign distance-dependent propagation delays to connected neuronal pairs, as described in the following subsection.

To enable a consistent comparison across different culture sizes, we considered four neuronal systems with different numbers of neurons $N$ and culture diameters $D$, while maintaining a constant neuronal surface density of approximately $637$ neurons/$\mathrm{mm}^2$. This density is consistent with experimental data on neuronal cultures~\cite{orlandi2013noise, montala2022rich}. Specifically, we considered $(N,D)=(500,1.0~\mathrm{mm})$, $(1{,}125,1.5~\mathrm{mm})$, $(2{,}000,2.0~\mathrm{mm})$, and $(3{,}125,2.5~\mathrm{mm})$. For each configuration, 10 independent realizations of the adjacency matrix were generated. Their mean degrees were $18.96\pm0.29$, $21.41\pm0.36$, $22.61\pm0.22$, and $23.39\pm0.22$, respectively, with the uncertainties representing the standard deviations across realizations. The mean degree increased moderately with culture size even though the neuronal density and characteristic axonal length ($\sigma_{\ell}=0.9~\mathrm{mm}$) were held fixed. Thus, as axonal length decreased relative to culture diameter, the average number of connections per neuron increased. Nonetheless, the networks retain comparable average connectivity. Importantly, no completely isolated neurons were observed in any of the realizations, ensuring that every neuron participated in the network connectivity.

\subsection{Neuronal dynamics}\label{sec:neuronal_dynamicas}

To describe the spiking dynamics of individual neurons, we assume that the neurons are identical and that they can be described through the Hodgkin--Huxley (HH) model~\cite{hodgkin1952quantitative}, which accounts for the generation of action potentials through voltage-dependent sodium and potassium currents, together with a passive leakage current~\cite{ermentrout2010mathematical}. The membrane potential $V_i(t)$ of neuron $i$ ($i=1,\ldots,N$) evolves according to
\begin{align}
C_\mathrm{M}\frac{dV_i}{dt}
&= -g_\mathrm{K}n_i^4(V_i-E_\mathrm{K})
 -g_\mathrm{Na}m_i^3h_i(V_i-E_\mathrm{Na}) +
 \\
 &-g_l(V_i-E_l)
 +I_{\mathrm{syn},i}(t)+\sqrt{\sigma_{\mathrm{noise}}}\xi_i(t),\\
\label{eq:HH_V}
\frac{dn_i}{dt}
&= \alpha_n (1-n_i)-\beta_n n_i,
 \\
\frac{dm_i}{dt}
&= \alpha_m (1-m_i)-\beta_m m_i,
 \\
\frac{dh_i}{dt}
&= \alpha_h(1-h_i)-\beta_h h_i.
\label{eq:HH_gates}
\end{align}
Here, $C_\mathrm{M}$ is the membrane capacitance, $g_\mathrm{K}$, $g_\mathrm{Na}$, and $g_l$ are the maximum ionic conductances, and $E_\mathrm{K}$, $E_\mathrm{Na}$, and $E_l$ are the corresponding reversal potentials. The variables $n_i$, $m_i$, and $h_i$ describe the gating dynamics of the potassium and sodium channels. The voltage-dependent rate functions $\alpha$ and $\beta$ are defined in terms of the dimensionless voltage $\tilde{V}_i=V_i/\mathrm{mV}$ as
\begin{align}
\alpha_n &= \frac{0.01(\tilde{V}_i+55)}
{1-\exp[-(\tilde{V}_i+55)/10]}, \\
\beta_n &= 0.125\exp[-(\tilde{V}_i+65)/80],
\\
\alpha_m &= \frac{0.1(\tilde{V}_i+40)}
{1-\exp[-(\tilde{V}_i+40)/10]}, \\
\beta_m &= 4\exp[-(\tilde{V}_i+65)/18],
\\
\alpha_h &= 0.07\exp[-(\tilde{V}_i+65)/20], \\
\beta_h &= \{1+\exp[-(\tilde{V}_i+35)/10]\}^{-1}.
\label{eq:alpha_beta}
\end{align}

The neurons are subjected to stochastic fluctuations through an additive Gaussian white-noise current in the membrane-voltage equation. This noise facilitates the spontaneous activation of the neurons and the presence of self-sustained activity in the network, a key feature of neuronal cultures~\cite{orlandi2013noise,hernandez2021noise,soriano2023neuronal}. The stochastic contribution is implemented using the Heun integration scheme~\cite{garcia2012noise}. The noise term is written as $\sqrt{\sigma_{\mathrm{noise}}}\xi_i(t)$, where $\xi_i(t)$ is a zero-mean Gaussian white-noise process with independent realizations across neurons and unit temporal delta correlation. At each integration step, the corresponding stochastic contribution is evaluated using independent standard normal random variables $\eta_i\sim\mathcal{N}(0,1)$. The noise intensity $\sigma_{\mathrm{noise}}^2$ is set to $1.5$ $\mu$A/cm$^2$ in the units implied by the current-density equation, and the integration time step is $\Delta t=0.01\,\mathrm{ms}$.
%
%
The noise strength is chosen to produce spontaneous firing activity in individual neurons of about $2.5$ activations/s, which is sufficient to trigger whole-network activity events The resulting voltage dynamics are illustrated in Fig.~\ref{fig:spatial_embedding}\textbf{(c)}. The remaining Hodgkin--Huxley parameters are adopted from the literature~\cite{ermentrout2010mathematical}. The membrane capacitance is set to $C_\mathrm{M}=1\,\si{\micro\farad\per\centi\meter\squared}$, while the maximum conductances are $g_\mathrm{Na}=120\,\si{\milli\siemens\per\centi\meter\squared}$, $g_\mathrm{K}=36,\si{\milli\siemens\per\centi\meter\squared}$, and $g_l=0.3,\si{\milli\siemens\per\centi\meter\squared}$. The corresponding reversal potentials are $E_\mathrm{Na}=50\,\si{\milli\volt}$, $E_\mathrm{K}=-77\,\si{\milli\volt}$, and $E_l=-54.4\,\si{\milli\volt}$. 

The network architecture (shaped by the connectivity matrix $A_{ij}$) and synaptic coupling parameters are included in the model through the synaptic currents. The synaptic current received by neuron $i$ depends on the activity of its presynaptic neurons and incorporates transmission delays associated with the spatial separation between neurons. The synaptic coupling current of the $i$th neuron is defined as
\begin{equation}
I_{i,\mathrm{syn}}(t)
=
\frac {\varepsilon}{\bar k} (E_{\mathrm{syn}}-V_i)
\sum_{j=1}^{N} A_{ij}\,s_j(t-\tau_{ij}),
\label{eq:coup_syn}
\end{equation}
where $\varepsilon$ is a free coupling parameter that controls the strength of synaptic interactions, $\bar k $ is the mean degree, $E_{\mathrm{syn}}=40$ $\SI{}{\milli\volt}$ is the synaptic reversal potential, characterizing an excitatory synapse, and $A_{ij}$ is the adjacency matrix element, equal to one if neuron $j$ is connected to neuron $i$ and zero otherwise. The variable $s_j(t-\tau_{ij})$ represents the fraction of bound synaptic receptors associated with presynaptic neuron $j$, evaluated at the earlier time $t-\tau_{ij}$. To describe its temporal evolution, we adopt the kinetic model proposed in~\cite{destexhe1994efficient} [Fig.~\ref{fig:spatial_embedding}\textbf{(c)}]:
\begin{equation}
\frac{ds_i}{dt}
=
\left(\frac{1}{\tau_{\mathrm r}}-\frac{1}{\tau_{\mathrm d}}\right)
\frac{1-s_i}{1+\exp[-(\tilde{V}_i(t)+20)]}
-\frac{s_i}{\tau_{\mathrm d}},
\label{eq_r_2}
\end{equation}
where $\tilde{V}_i=V_i/\mathrm{[mV]}$ is the dimensionless membrane potential, and $\tau_{\mathrm r}$ and $\tau_{\mathrm d}$ are the synaptic rise and decay time constants, respectively, set to $0.4\,\mathrm{ms}$ and $2.0\,\mathrm{ms}$.

To account for the spatial embedding of the network, the transmission delay between neurons $i$ and $j$ is defined as
\begin{equation}
\tau_{ij}=\frac{d_{ij}}{v},
\label{eq:delay}
\end{equation}
where $d_{ij}$ is the Euclidean distance between neurons $i$ and $j$, and $v$ is the signal propagation velocity. We employ the Euclidean distance instead of axonal length to mimic the experimental observation that, once a connection is established, axons are tensed to minimize wiring cost, effectively shaping a straight line from any two connected neurons. 

The propagation velocity $v$ will be considered as a free parameter in our study to explore how signal transmission timescales influence collective neuronal dynamics. Experimental studies of cultured hippocampal networks have reported activity-front propagation velocities ranging from approximately $30$ to $150\,\mathrm{mm/s}$, depending on network connectivity and synaptic conditions \cite{feinerman2005signal,jacobi2010bdnf}. In particular, Jacobi et al. showed that increasing excitatory connectivity---through a biochemical stimulation  that promoted connectivity formation---increased the propagation velocity of activity fronts in neuronal cultures~\cite{jacobi2010bdnf}. These measurements give an experimental reference for the choice of propagation velocities in network models, although they describe the propagation of collective activity via successive synaptic interactions. For a fixed spatial configuration, increasing $v$ reduces the transmission delays associated with all connected neuronal pairs and vice versa. The coupling strength $\varepsilon$ controls the strength of synaptic interactions. By varying both $\varepsilon$ and $v$, we investigate how synaptic coupling and distance-dependent transmission delays jointly influence synchronization in the spatially embedded neuronal network.

\subsection{Phase quantification}\label{sec:phase}

To quantify the degree of temporal coordination of neuronal activity, we assign a phase variable to each neuron based on the occurrence of its action potentials. Although the membrane potential of an individual neuron evolves continuously, its spiking dynamics can be interpreted in terms of successive oscillatory cycles, with each spike marking a characteristic event within the cycle. 

Several approaches have been proposed to associate a phase with neuronal dynamics, including the Hilbert transform~\cite{pikovsky1997phase}, generalized phase~\cite{davis2020spontaneous}, wavelet-based methods~\cite{koronovskii2004chaotic,hata2010synchronization}, and phase-reduction techniques~\cite{perez2022quantitative}. Here, we use a simple spike-based definition of phase~\cite{ivanchenko2004phase}. A spike is identified when the membrane potential crosses the threshold $V_{\mathrm{th}}=-20\,\mathrm{mV}$ with a positive time derivative. Figure~\ref{fig:spatial_embedding}\textbf{c} depicts four spike occurrences. Let $t_{\ell,i}$ denote the time of the $\ell$-th spike of neuron $i$ then, between two consecutive spikes, the phase is defined by linear interpolation as
\begin{equation}
\varphi_i(t)=2\pi \ell+
2\pi\frac{t-t_{\ell,i}}{t_{\ell+1,i}-t_{\ell,i}},
\qquad
t_{\ell,i}\leq t<t_{\ell+1,i}.
\label{eq:phase}
\end{equation}
Thus, the phase increases continuously by $2\pi$ between successive spikes, completing one cycle at each detected firing event. This definition provides a common phase representation for comparing the timing of neuronal firing across the network.

The global phase coherence of the network at time $t$ is quantified using the Kuramoto order parameter~\cite{kuramoto1975self},
\begin{equation}
{r}(t)=\left|\frac{1}{N}\sum_{j=1}^{N}
e^{\imath\varphi_j(t)}\right|,
\label{eq:kuramoto}
\end{equation}
where $\varphi_j(t)$ is the phase of neuron $j$ at time $t$ and $\imath=\sqrt{-1}$. The global phase coherence over the observation interval is quantified by the time-averaged Kuramoto order parameter,
\begin{equation}
R = \frac{1}{f-i}\sum_{k=i}^{f} r(t_k),
\label{Rav}
\end{equation}
where $t_\mathrm i=i\Delta t$ and $t_\mathrm f=f\Delta t$ are the initial and final times of the observation interval, and $\Delta t$ is the integration step. $r$ and $R$ range from zero to one. A value of $R=1$ corresponds to complete phase alignment, whereas a value close to zero indicates a highly dispersed phase distribution, as occurs when the phases are approximately uniformly distributed around the unit circle.

Although $r(t)$ provides a global measure of phase coherence, it does not explicitly describe how synchronization depends on the spatial separation between neurons. To characterize pairwise phase relationships, we define the phase correlation between neurons $i$ and $j$ as
\begin{equation}
C_{ij}=
\left\langle
\cos\left[\varphi_i(t)-\varphi_j(t)\right]
\right\rangle_t,
\label{eq:Cij}
\end{equation}
where $\langle\cdot\rangle_t$ denotes a temporal average over the observation interval. This measure ranges from $-1$ to $1$, with positive values indicating a tendency toward in-phase activity, negative values indicating a tendency toward anti-phase activity, and values near zero indicating no persistent preference for either relationship. Pairwise phase correlations provide a more detailed characterization of collective dynamics than a single global order parameter, as they preserve information about individual neuronal pairs \cite{menara2022functional,wuster2020spatial}. Here, we use $C_{ij}$ to directly quantify phase alignment as a function of inter-neuronal distance in the presence of distance-dependent transmission delays.

To investigate the spatial dependence of phase coherence, pairwise correlations are grouped into distance bins according to the Euclidean distance between neurons. The distance-dependent phase correlation is defined as
\begin{equation}
C(d)=
\left\langle C_{ij}\right\rangle_{d_{ij}\in[d,d+\Delta d]},
\label{eq}
\end{equation}
where $d_{ij}$ is the distance between neurons $i$ and $j$, and $\Delta d = 0.01,\mathrm{mm}$ is the bin width. Thus, $C(d)$ quantifies the average phase relationship between neuron pairs separated by distances within a given bin, regardless of whether they are directly connected. In particular, the first bin, corresponding to $d_{ij}\in[0,\Delta d)$ ($C(d=\delta d)$), captures phase correlations between nearby neurons and therefore provides a measure of local phase coherence. Together, $R$ and $C(d)$ provide complementary descriptions of collective dynamics: $R$ measures global phase coherence, whereas $C(d)$ reveals how phase relationships vary with spatial separation.

\section{Results}

All simulations are performed using the second-order Heun method with an integration time step of $\Delta t=0.01\,\mathrm{ms}$. The initial and final times of the observation interval during which the order parameter is averaged, Eq.~(\ref{Rav}), are $t_\mathrm i = 1{,}000$ $\SI{}{\milli\second}$ and $t_\mathrm f = 10{,}000$ $\SI{}{\milli\second}$.

Stochastic fluctuations are included through an additive Gaussian noise term with amplitude $\sigma^2_{\mathrm{noise}}=1.5$ $\mu$A/cm$^2$, as described in the previous section. The two free control parameters investigated in this study are the coupling strength $\varepsilon$ and the signal propagation velocity $v$, which determine the strength of neuronal interactions and the associated transmission delays, respectively. For each parameter set, the neuronal dynamics are simulated for $10{,}000\,\mathrm{ms}$, with the first $1{,}000\,\mathrm{ms}$ discarded to eliminate transient effects. This observation interval allows the spike-based phase definition introduced in Sec.~\ref{sec:phase} to be applied throughout the network. We initially consider a reference culture comprising $N=2{,}000$ neurons distributed within a circular region of diameter $D=2\,\mathrm{mm}$, corresponding to a surface density of approximately $637$ neurons/$\mathrm{mm}^2$. This configuration is one of four culture sizes considered in this study, all constructed to maintain the same neuronal surface density. For each propagation velocity $v$, simulations start from the uncoupled state ($\varepsilon=0$), and the coupling strength is gradually increased in increments of $\delta\varepsilon=0.025$. For each $\varepsilon$, the final state obtained at the preceding coupling value is used as the initial condition, and the delay history is carried over to preserve temporal continuity. At $\varepsilon=0$, delayed interactions do not influence the dynamics because the neurons evolve independently.

\subsection{Dynamic regimes}

\begin{figure*}[t]
    \centering
    \includegraphics[width=.9\linewidth]{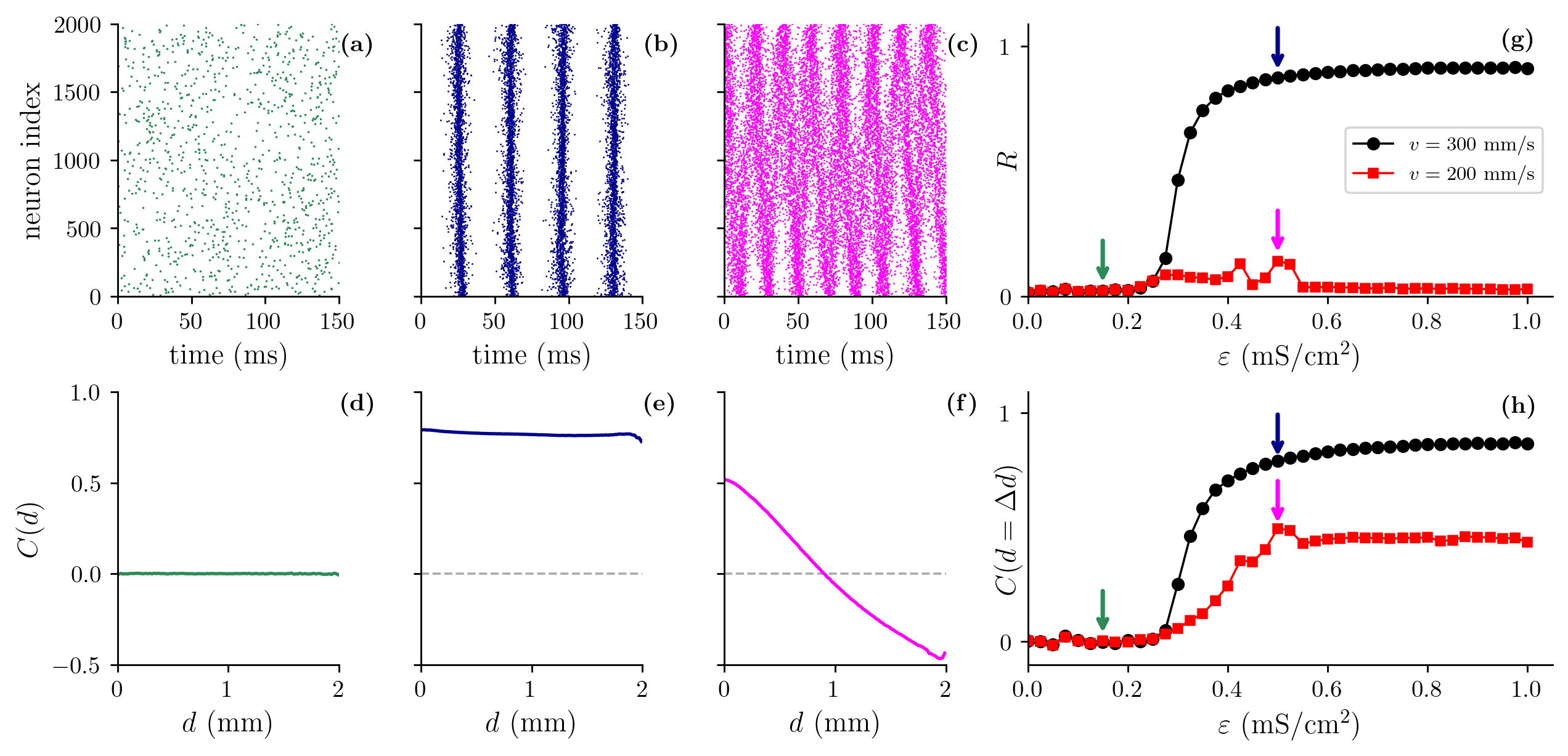}
       \caption{Collective dynamics, phase synchronization, and spatial phase correlations in a spatially embedded neuronal network with $N=2{,}000$ neurons distributed within a circular region of diameter $D=2\,\mathrm{mm}$ and surface density $\rho\approx637$ neurons/$\mathrm{mm}^2$. (a--c) Representative raster plots showing (a) incoherent activity ($v=300$ \SI{}{\milli\meter/\second}, $\varepsilon=0.15$ $\SI{}{\micro\ampere/\centi\meter^2}$), (b) highly coherent activity ($v=300$ \SI{}{\milli\meter/\second}, $\varepsilon=0.5$ $\SI{}{\micro\ampere/\centi\meter^2}$), and (c) structured but globally incoherent activity ($v=200$ \SI{}{\milli\meter/\second}, $\varepsilon=0.65$ $\SI{}{\micro\ampere/\centi\meter^2}$). Each dot represents a spike detected when the membrane potential crosses $-20\,\mathrm{mV}$ with a positive derivative. (d--f) Distance-dependent phase correlation $C(d)$ for the regimes shown in (a--c), respectively. (g) Kuramoto order parameter $R$ as a function of $\varepsilon$ for $v=200\,\mathrm{mm/s}$ (red squares) and $v=300\,\mathrm{mm/s}$ (black circles).  (h) Local phase coherence, quantified by $C(\Delta d)$, as a function of $\varepsilon$ for the same propagation velocities. Arrows indicate the parameter values corresponding to the raster plots in (a--c).}
 
    \label{fig:raster}
\end{figure*}

Figure~\ref{fig:raster} illustrates the collective dynamics observed in the reference culture for different coupling strengths $\varepsilon$ and propagation velocities $v$. The raster plots reveal distinct forms of spatiotemporal organization. At low coupling strength, neuronal firing is irregular and lacks clear population-wide temporal organization [Fig.~\ref{fig:raster}\textbf{(a)}]. Increasing the coupling strength can lead to a highly coherent regime, characterized by prominent vertical bands of activity indicating the temporal coherence of neuronal firing events [Fig.~\ref{fig:raster}\textbf{(b)}]. The simulations also reveal a structured but globally incoherent regime [Fig.~\ref{fig:raster}\textbf{(c)}], demonstrating that low global phase coherence does not necessarily imply an absence of spatiotemporal organization. The distance-dependent phase correlations provide further insight into these regimes [Fig.~\ref{fig:raster}\textbf{(d--f)}]. In the incoherent regime, $C(d)$ remains close to zero across the culture [Fig.~\ref{fig:raster}\textbf{(d)}]. In contrast, the coherent regime exhibits strong positive correlations across the spatial extent of the system [Fig.~\ref{fig:raster}\textbf{(e)}]. Notably, the structured but globally incoherent regime displays a gradual decay of $C(d)$ with increasing distance, transitioning from positive to negative correlations [Fig.~\ref{fig:raster}\textbf{(f)}]. This pattern indicates that phase relationships vary systematically with spatial separation, even in the absence of strong global coherence. The diagonal-like structures observed in the raster plot of Fig.~\ref{fig:raster}\textbf{(c)} may be related to the spatial embedding of the neuronal culture and the ordering of neurons by their horizontal positions. 

Since neurons are indexed from left to right, their indices retain information about their spatial arrangement. Consequently, neurons located farther apart in the culture tend to have larger index separations. Under distance-dependent transmission delays, larger spatial separations lead to longer delays, potentially producing systematic differences in the timing of neuronal activity across the population. This mechanism may contribute to the formation of diagonal-like structures in the raster plot. Consistently, the gradual decay of $C(d)$ with distance in Fig.~\ref{fig:raster}\textbf{(f)} indicates that phase relationships become increasingly different for more distant neuronal pairs. This behavior reveals spatially organized phase relationships despite the absence of strong global coherence, distinguishing this regime from conventional incoherent activity. Additional results are provided in the Supplementary Material, including the effect of high propagation velocities, which effectively suppress transmission delays (Sec. I), the extension of the analysis to random networks with distance-dependent delays (Sec. II), and supplementary videos illustrating the temporal evolution of the different dynamical regimes in the neuronal culture (Sec. III).

The observed dynamic regimes are consistent with the global synchronization levels quantified by the Kuramoto order parameter [Fig.~\ref{fig:raster}\textbf{(g)}]. For $v=200\,\mathrm{mm/s}$, $R$ remains low throughout the explored coupling range. However, Fig.~\ref{fig:raster}\textbf{(h)} shows that local phase coherence increases with $\varepsilon$ even at this lower propagation velocity, indicating that stronger coupling enhances phase alignment between nearby neurons without producing global synchronization. In contrast, for $v=300\,\mathrm{mm/s}$, the increase in local coherence accompanies a transition toward a highly synchronized state as $\varepsilon$ increases. Together, these results highlight the complementary roles of the Kuramoto order parameter and the distance-dependent phase correlation: the former quantifies global phase coherence, whereas the latter captures local phase relationships and their dependence on spatial separation.

\subsection{Impact of coupling strength $\varepsilon$ and propagation velocity $v$}

\begin{figure*}
    \centering
    \includegraphics[width=0.55\linewidth]{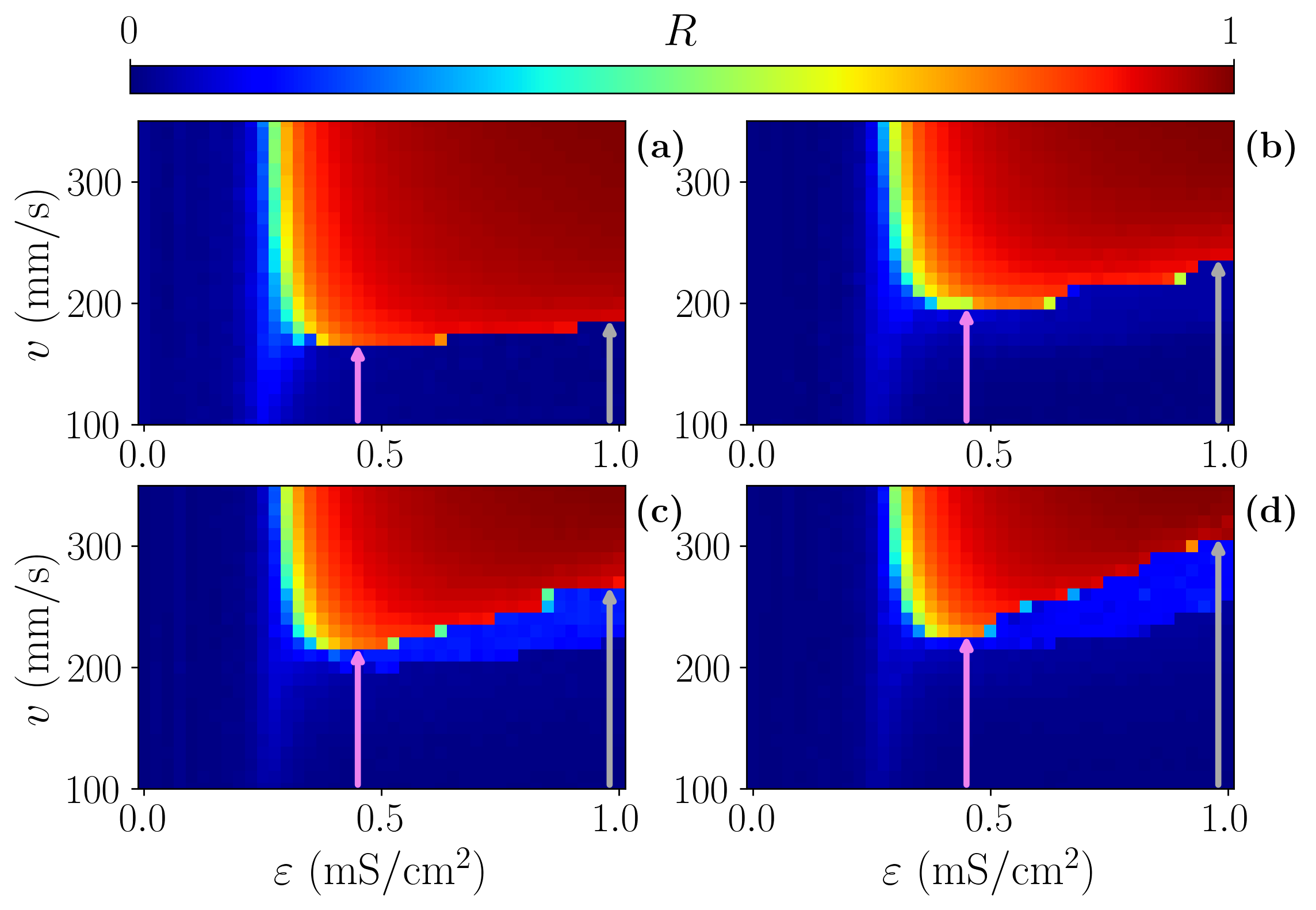}
\raisebox{.025\height}{\includegraphics[width=0.4\linewidth]{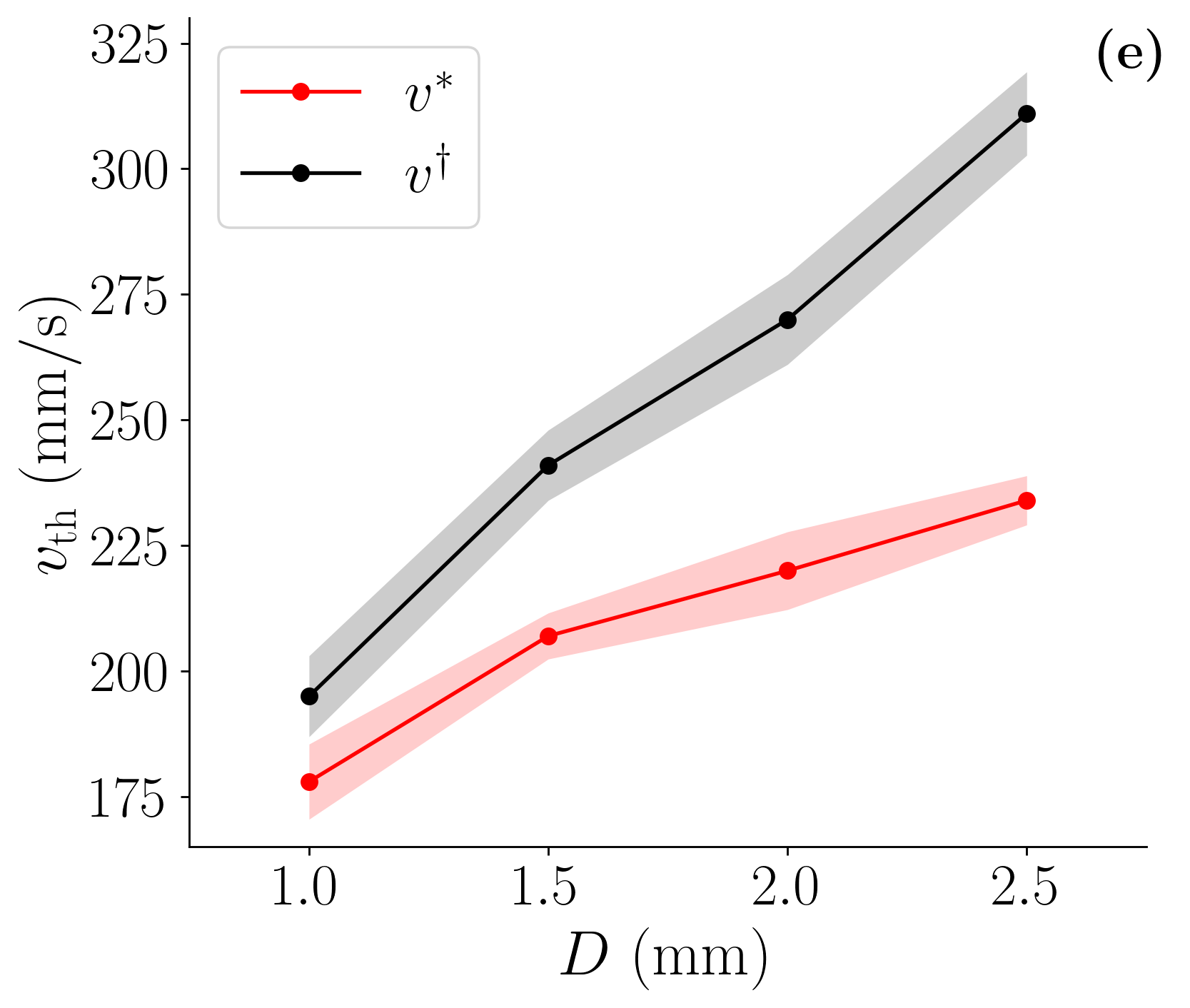}}
   \caption{Kuramoto order parameter $R$ as a function of the coupling strength $\varepsilon$ and propagation velocity $v$ for neuronal cultures with an approximately constant surface density of $\rho\approx637$ neurons/$\mathrm{mm}^2$. Panels (a)--(d) correspond to cultures containing $N=500$, $1{,}125$, $2{,}000$, and $3{,}125$ neurons, with diameters $D=1.0$, $1.5$, $2.0$, and $2.5\,\mathrm{mm}$, respectively. The color scale ranges from $R=0$ (blue) to $R=1$ (red). The violet and gray arrows indicate, respectively, the minimum propagation velocity $v^*$ at which synchronization is first observed and the minimum velocity $v^\dagger$ for which synchronization persists throughout the remaining coupling-strength interval up to $\varepsilon=1$. The transition toward high phase coherence shifts to higher propagation velocities as the culture size increases. Panel (e) summarizes these characteristic velocities as a function of culture diameter, with $v^*$ shown in red and $v^\dagger$ in black. Shading represents the standard deviation across 10 independent network realizations.}
 
    \label{fig:sync}
\end{figure*}

To further investigate how the coupling strength $\varepsilon$ and propagation velocity $v$ influence synchronization across different culture sizes, Fig.~\ref{fig:sync} presents the Kuramoto order parameter over the explored parameter space. The coupling strength varies from $\varepsilon=0$ to $\varepsilon=1$ in increments of $\delta\varepsilon=0.025$, while the propagation velocity ranges from $v=100$ to $v=350$ $\SI{}{\milli\meter/\second}$ in increments of $0.01$. The color scale represents the Kuramoto order parameter, from $R=0$ (blue) to $R=1$ (red). Panels (a)--(d) correspond to cultures with $N=500$, $1{,}125$, $2{,}000$, and $3{,}125$ neurons and diameters $D=1.0$, $1.5$, $2.0$, and $2.5\,\mathrm{mm}$, respectively. The transition toward high phase coherence shifts to higher propagation velocities as the culture diameter increases. At a fixed propagation velocity, larger cultures involve longer transmission delays between spatially separated neurons, which may hinder the establishment of global phase coherence. To quantify this behavior, we identify two characteristic propagation velocities. The first, $v^*$, is the minimum velocity at which synchronization is observed for at least one coupling strength within the explored interval. The second, $v^\dagger$, is the minimum velocity for which synchronization persists throughout the remaining coupling-strength interval up to $\varepsilon=1$. These thresholds are indicated by the violet and gray arrows, respectively, in panels (a)--(d), and their dependence on culture diameter is summarized in panel (e). Their distinction separates the initial emergence of synchronization from its persistence as the coupling strength increases.

\begin{figure*}
\centering
\includegraphics[width=.9\linewidth]{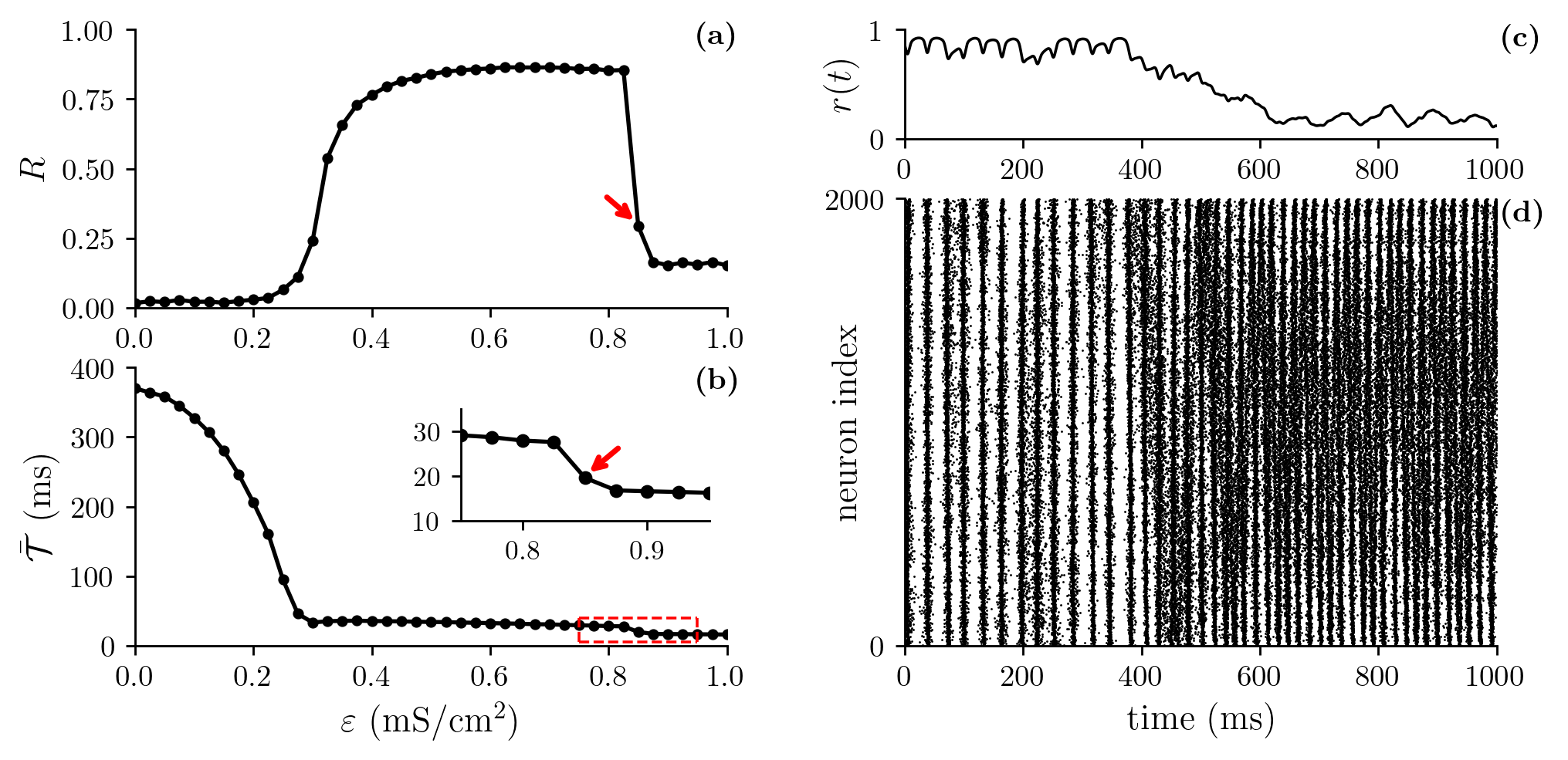}
 \caption{Characterization of the loss of synchronization as the coupling strength increases for a representative network configuration. (a) Kuramoto order parameter $R$ as a function of the coupling strength $\varepsilon$, illustrating the loss of synchronization at higher coupling strengths. (b) Mean oscillation period $\bar{\mathcal{T}}$ as a function of $\varepsilon$; the inset magnifies the region where a pronounced period reduction occurs. (c) Temporal evolution of the Kuramoto order parameter near the loss of synchronization at $\varepsilon=0.85$. (d) Corresponding neuronal raster plot illustrating changes in spike-time coordination. In (c) and (d), time is measured in milliseconds, and neuron indices follow the spatial ordering used in the raster plot.}
\label{fig:per}
\end{figure*}

The distinction between $v^*$ and $v^\dagger$ indicates that the emergence of synchronization does not necessarily imply its persistence as the coupling strength increases. To investigate this behavior, we examine the mean oscillation period $\bar{\mathcal T}$ as a function of $\varepsilon$ and analyze the temporal evolution of the order parameter near the loss of synchronization. Figure~\ref{fig:per} presents these results for a representative network configuration.

Figure~\ref{fig:per} allows us to examine the relationship between changes in the oscillation period and the loss of synchronization. The reduction in the mean period near the transition suggests an association between the characteristic timescale of neuronal activity and the persistence of phase coherence. The temporal evolution of $R(t)$ and the corresponding raster plot provide complementary views of this transition, illustrating the loss of global phase coherence and changes in neuronal spike-time coordination. Notably, the maximum transmission delay remains much shorter than the characteristic oscillation period in all cases examined. Thus, the loss of synchronization occurs even when the maximum delay is substantially shorter than the oscillation period. This observation motivates further investigation of how distance-dependent delays interact with neuronal timescales, although the present results alone do not establish that the reduction in period causes the loss of synchronization.

\subsection{Synchronization regime and system size}

To understand the dependence of the synchronization regime on system size observed in Fig.~\ref{fig:sync}, we consider the phase lag induced by distance-dependent transmission delays. For two neurons separated by a distance $d_{ij}$, the transmission delay is given by Eq.~(\ref{eq:delay}), 
%
$\tau_{ij}=\frac{d_{ij}}{v}$,
%
where $v$ is the signal propagation velocity. Assuming a characteristic neuronal oscillation period $\mathcal T$, the phase difference associated with this delay can be approximated as
\begin{equation}
\Delta\varphi_{ij}\approx\omega\tau_{ij}
=\frac{2\pi d_{ij}}{v\mathcal T},
\label{eq:phase_lag}
\end{equation}
where $\omega=2\pi/\mathcal T$ is the characteristic angular frequency. This approximation assumes that the phase evolves approximately uniformly over the time interval considered.

We now consider the largest spatial separation of the system, which is equal to its diameter $D$. The corresponding maximum transmission delay is therefore
\begin{equation}
\tau_{\max} = \frac{D}{v}.
\label{eq:max_delay}
\end{equation}
Substituting this expression into Eq.~\eqref{eq:phase_lag} yields the characteristic phase lag associated with the largest separation:
\begin{equation}
\Delta\varphi_{\max}=
\frac{2\pi D}{v\mathcal T}.
\label{eq:max_phase_lag}
\end{equation}
To estimate the propagation velocity at which the phase lag between the most distant neurons reaches half an oscillation cycle, corresponding to an anti-phase relationship, we impose the condition $\Delta\varphi =\pi$. This gives
\begin{equation}
\frac{2\pi D}{v_\mathrm{th}\mathcal T}=\pi,
\end{equation}
from which we obtain the characteristic velocity
\begin{equation}
v_\mathrm{th}=\frac{2D}{\mathcal T}.
\label{eq:critical_velocity}
\end{equation}
Equation~\eqref{eq:critical_velocity} defines a theoretical velocity scale rather than an exact synchronization threshold. For an approximately constant oscillation period, it predicts a linear dependence on the culture diameter. At a fixed propagation velocity, increasing the culture diameter increases the maximum transmission delay and the corresponding estimated phase lag between the most distant neurons. When $v<v_{\mathrm{th}}$, the estimated phase lag exceeds $\pi$, potentially allowing substantial phase differences to develop across the culture. Conversely, when $v>v_{\mathrm{th}}$, the estimated phase lag remains below $\pi$ even across the largest separation. These conditions provide a heuristic indication of the relative importance of propagation delays, but neither condition alone determines whether the entire network synchronizes.

The theoretical scale $v_{\mathrm{th}}$ should be distinguished from the empirical thresholds $v^*$ and $v^\dagger$ identified in Fig.~\ref{fig:sync}. The former follows from a simplified phase-lag criterion, whereas the latter characterize the observed emergence and persistence of synchronization in the simulated networks. Because the synaptic interactions are excitatory, the coupling strength $\varepsilon$ may influence both neuronal coordination and the characteristic timescale of activity. If the oscillation period varies with $\varepsilon$, the theoretical velocity scale also becomes coupling-dependent through $\mathcal{T}=\mathcal{T}(\varepsilon)$. Consequently, the proportionality $v_{\mathrm{th}}\propto D$ holds when the characteristic period is approximately constant, whereas the empirical synchronization thresholds may additionally depend on coupling strength, network connectivity, and the distribution of transmission delays. Finally, because the number of neurons and the culture diameter increase simultaneously in our simulations, their respective contributions to the observed trends cannot be separated in the present analysis.

\section{Discussion}

Understanding the role of delays is crucial for neuroscience applications. Finite transmission times shape the dynamics of neural circuits by delaying both local feedback and communication between brain regions. In distributed sensorimotor systems, the timing of feedback can affect the stability of coordinated responses, whereas in neuronal networks, delays can also give rise to diverse collective regimes, including coherent firing, neuronal avalanches, and irregular firing~\cite{Gong_prl_2007,Prasad_2011,Tass_chaos_2018,Khoshkhou_frontiers_2019,Schoell_2019,chalk_pnas_2024,Coombes_2026}. Previous studies of collective neuronal dynamics have considered a range of single-neuron models~\cite{Izhikevich}, synaptic mechanisms, coupling topologies, and delay distributions. Here, we focused on how transmission delays and connectivity are linked by the geometry of a neuronal culture. We modeled a two-dimensional network of Hodgkin–Huxley neurons to represent the spatially-embedded planar geometry of an {\em in vitro} culture. For each connected pair, we assigned a transmission delay by dividing the Euclidean distance between the neurons by the propagation velocity.

We showed that collective dynamics depend on the synaptic coupling strength, the spatial extent of the network and the timescale of signal propagation. The results revealed distinct dynamical regimes, including highly synchronized activity and locally structured but globally incoherent dynamics. In particular, distance-dependent phase correlations unveiled spatial organization that is not detected by the global Kuramoto order parameter. By systematically varying the coupling strength and propagation velocity, we identified two characteristic velocities, $v^*$ and $v^\dagger$, associated with the emergence and persistence of synchronization: $v^*$ represents the minimum propagation velocity at which synchronization is first observed (for the lowest coupling strength) while $v^\dagger$ represents the minimum velocity for which synchronization
persists even under strong coupling.

The distinction between $v^*$ and $v^\dagger$ is due to the fact that synchronization can be stable in a limited range of coupling strengths, and the network may not synchronize when the coupling strength is too large 
The observed dependence of these characteristic velocities on culture diameter further highlights the role of spatial extent in shaping collective neuronal dynamics. Our results therefore suggest that, at a fixed coupling strength, modifying the propagation velocity provides a potential means of controlling the degree of synchronization. In particular, decreasing the propagation velocity increases transmission delays and may disrupt synchronized activity under appropriate network conditions. This possibility may be relevant to systems in which signal transmission timescales can be modulated, although the effectiveness of this strategy depends on the coupling strength, network structure, and dynamical regime.

The theoretical estimate based on the phase lag associated with the largest spatial separation provides a characteristic velocity scale for interpreting the numerical results. However, this estimate is not an exact synchronization threshold, since collective dynamics depend on the distribution of transmission delays, network connectivity, and the characteristic timescale of neuronal activity. The observed changes in the mean oscillation period near the loss of synchronization further suggest that the interplay between neuronal timescales and transmission delays deserves closer investigation. In particular, determining whether changes in the oscillation period contribute directly to the loss of synchronization will require additional analyses.

Several limitations should be considered when interpreting these results. First, the network topology is constructed from geometrical rules involving neuronal positions and axonal growth. Consequently, increasing the culture diameter while maintaining a fixed neuronal surface density changes both the number of neurons and the spatial distribution of connections. For sufficiently large domains, the finite axonal lengths may produce increasingly sparse networks and potentially isolated neurons, limiting the applicability of the present construction to larger spatial scales. Moreover, because neuronal number and culture diameter vary simultaneously in the configurations considered here, their individual contributions to the observed synchronization trends cannot be separated. Second, extending the model to spatial scales of several centimeters, as relevant to large-scale brain networks, requires additional considerations. Real brain tissue is spatially heterogeneous, with variations in neuronal density, connectivity, axonal architecture, and signal transmission properties across regions. A homogeneous spatial embedding with a single propagation velocity cannot capture these features in full. 

Future work could incorporate heterogeneous propagation velocities, region-dependent connectivity, and more realistic anatomical constraints to investigate how spatial heterogeneity influences delay-induced synchronization in larger neuronal systems. The model could also distinguish excitatory and inhibitory neurons, which account for approximately 80\% and 20\% of neurons, respectively, in cortical cultures~\cite{soriano2008development}. Varying the relative strengths of excitatory and inhibitory coupling would help establish whether their interplay alters spatiotemporal activity patterns or shifts the characteristic velocities $v^*$ and $v^\dagger$. A further extension could explicitly consider activity-dependent conduction, e.g., to incorporate plasticity, or explore progressive disease-related degradation of axonal myelination. All these aspects could be potentially explored experimentally {\em in vitro}, providing the model to understand and predict experimental observations.

Overall, this study highlights the importance of explicitly incorporating spatial embedding and distance-dependent transmission delays when investigating collective neuronal dynamics. By combining global synchronization measures with distance-resolved phase correlations, the proposed framework provides a way to characterize both the overall coherence and the spatial organization of neuronal activity. These results motivate further investigations into how propagation timescales, network architecture, and spatial heterogeneity jointly shape synchronization in biologically inspired neuronal networks. Indeed, several models of neuronal cultures reproduce key experimental observations without explicitly representing transmission delays~\cite{orlandi2013noise,montala2022rich,houben2025role}. A direct comparison with experimental recordings could establish whether incorporating distance-dependent delays improves predictions of how activity fronts propagate and which spatiotemporal patterns emerge.

\acknowledgments

C.M. acknowledges the support of project PID2024-160573NB-I00 funded by MICIU/AEI/10.13039/501100011033 and FEDER, UE. J.S. acknowledges support from the European Union Horizon 2020 research and innovation program under Grant No. 964877 (project NEU-CHiP), financial support from the Spanish Ministerio de Ciencia e Innovación under Project No. PID2022-137713NB-C22, funded by MCIU/AEI/10.13039/501100011033 and by ERDF/EU, and by the Generalitat de Catalunya under Project No. 2021-SGR-00450. B.R.R.B acknowledges Conselho Nacional de Desenvolvimento Cient\'ifico e Tecnol\'ogico Grant No. 150376/2026-0 (INCT-NeuroComp) and Coordena\c{c}\~ao de Aperfei\c{c}oamento de Pessoal de N\'ivel Superior (CAPES).


\bibliography{references.bib}

@article{boaretto_2025,
  title={Noise-induced extreme events in Hodgkin–Huxley neural networks},
  author={Boaretto, B. R. R and Macau, E. E. N. and Masoller, C.},
  journal={Chaos, Solitons and Fractals},
  volume={194},
  pages={116133},
  year={2025}
}

@article{boaretto_2026,
  title={Identifying and characterizing noise-induced avalanches and extreme events in spiking networks},
  author={Boaretto, B. R. R and Macau, E. E. N. and Masoller, C.},
  journal={Neurocomputing},
  volume={704},
  pages={134847},
  year={2026}
}

@article{singer_stimulus_cat_1989,
  title={Stimulus-specific neuronal oscillations in orientation columns of cat visual cortex},
  author={Gray, C. M. and Singer, W.},
  journal={PNAS},
  volume={86},
  pages={1698-1702},
  year={1989}
}

@article{entrained_rhythmic_memory_nature_2008,
  title={Entrained rhythmic activities of neuronal ensembles as perceptual memory of time interval},
  author={Sumbre, G. and Muto, A. and Baier, H. and Pool, M. M.},
  journal={Nature},
  volume={246},
  pages={102},
  year={2008}
}

@article{distributed_delays_2008,
  title={Can distributed delays perfectly stabilize dynamical networks?},
  author={Omi, T. and Shinomoto, S.},
  journal={Phys. Rev. E},
  volume={77},
  pages={046214},
  year={2008}
}

@article{pulsed_coupling_prl_2005,
  title={Synchronization of Bursting Neurons: What Matters in the Network Topology},
  author={Belykh, I. and de Lange, E. and Hasler, M.},
  journal={Phys. Rev. Lett.},
  volume={94},
  pages={188101},
  year={2005}
}

@article{functional_networks_nature_2004,
  title={Excitatory cortical neurons form fine-scale functional networks},
  author={Yoshimura, Y. and Dantzker, J. L. M.  and Callaway, E. M.},
  journal={Nature},
  volume={433},
  pages={868},
  year={2005}
}

@article{delay_small_world_prl_2004,
  title={Self-Sustained Activity in a Small-World Network of Excitable Neurons},
  author={Roxin, A. and Riecke, H. and Solla, S. A.},
  journal={Phys. Rev. Lett.},
  volume={92},
  pages={198101},
  year={2004}
}

@article{delay_enhanced_synch_prl_2004,
  title={Enhancement of Neural Synchrony by Time Delay},
  author={Dhamala, M. and Jirsa, V. K. and Ding, M.},
  journal={Phys. Rev. Lett.},
  volume={92},
  pages={074104},
  year={2004}
}

@article{ring_with_delay_PhysicaD_2003,
  title={Hopf bifurcating periodic orbits in a ring of neurons with delays},
  author={Guo, S. and Huang, L.},
  journal={Physica D},
  volume={183},
  pages={19--44},
  year={2003}
}

@article{multiplex_csf_2021,
  title={Control of coherence resonance in multiplex neural networks},
  author={Masoliver, M. and Masoller, C. and Zakharova, A.},
  journal={Chaos, Solitons and Fractals},
  volume={145},
  pages={110666},
  year={2021}
}

@article{magnasco_chaos_2018,
  title={Complex spatiotemporal behavior and coherent excitations in critically-coupled chains of neural circuits},
  author={Alonso, L. M. and Magnasco, M. O.},
  journal={Chaos},
  volume={28},
  pages={093102},
  year={2018}
}

@article{masoller_linear_chain,
  title={Quantifying wave propagation in a chain of FitzHugh–Nagumo neurons},
  author={Messee Goulefack, L. and Masoller, C. and Yamapi, R. and Anteneodo, C.},
  journal={Chaos},
  volume={35},
  pages={033110},
  year={2025}
}

@article{orlandi2013noise,
  title={Noise focusing and the emergence of coherent activity in neuronal cultures},
  author={Orlandi, J. G. and Soriano, J. and Alvarez-Lacalle, E. and Teller, S. and Casademunt, J.},
  journal={Nature Physics},
  volume={9},
  number={9},
  pages={582--590},
  year={2013},
  publisher={Nature Publishing Group UK London}
}

@article{hodgkin1952quantitative,
  title={A quantitative description of membrane current and its application to conduction and excitation in nerve},
  author={Hodgkin, A. L. and Huxley, A. F.},
  journal={The Journal of Physiology},
  volume={117},
  number={4},
  pages={500},
  year={1952},
  publisher={Wiley-Blackwell}
}

@book{ermentrout2010mathematical,
  title={Mathematical foundations of neuroscience},
  author={Ermentrout, B. and Terman, D. H.},
  volume={35},
  year={2010},
  publisher={Springer}
}

@article{destexhe1994efficient,
  title={An efficient method for computing synaptic conductances based on a kinetic model of receptor binding},
  author={Destexhe, A. and Mainen, Z. F. and Sejnowski, T. J.},
  journal={Neural Computation},
  volume={6},
  number={1},
  pages={14--18},
  year={1994},
  publisher={MIT Press}
}

@book{garcia2012noise,
  title={Noise in spatially extended systems},
  author={Garc{\'\i}a-Ojalvo, J. and Sancho, J.},
  year={2012},
  publisher={Springer Science \& Business Media}
}

@article{ivanchenko2004phase,
  title={Phase synchronization in ensembles of bursting oscillators},
  author={Ivanchenko, M. V. and Osipov, G. V. and Shalfeev, V. D. and Kurths, J.},
  journal={Physical Review Letters},
  volume={93},
  number={13},
  pages={134101},
  year={2004},
  publisher={APS}
}

@article{pikovsky1997phase,
  title={Phase synchronization of chaotic oscillations in terms of periodic orbits},
  author={Pikovsky, A. and Zaks, M. and Rosenblum, M. and Osipov, G. and Kurths, J.},
  journal={Chaos},
  volume={7},
  number={4},
  pages={680--687},
  year={1997},
  publisher={American Institute of Physics}
}

@article{koronovskii2004chaotic,
  title={Chaotic phase synchronization studied by means of continuous {Wavelet} transform},
  author={Koronovskii, A. A. and Hramov, A. E.},
  journal={Technical Physics Letters},
  volume={30},
  pages={587--590},
  year={2004},
  publisher={Springer}
}

@article{perez2022quantitative,
  title={Quantitative comparison of the mean--return-time phase and the stochastic asymptotic phase for noisy oscillators},
  author={P{\'e}rez-Cervera, A. and Lindner, B. and Thomas, P. J.},
  journal={Biological Cybernetics},
  volume={116},
  number={2},
  pages={219--234},
  year={2022},
  publisher={Springer}
}

@article{hata2010synchronization,
  title={Synchronization of uncoupled oscillators by common gamma impulses: From phase locking to noise-induced synchronization},
  author={Hata, S. and Shimokawa, T. and Arai, K. and Nakao, H.},
  journal={Physical Review E},
  volume={82},
  number={3},
  pages={036206},
  year={2010},
  publisher={APS}
}

@inproceedings{kuramoto1975self,
  title={Self-entrainment of a population of coupled non-linear oscillators},
  author={Kuramoto, Y.},
  booktitle={International symposium on mathematical problems in theoretical physics},
  pages={420--422},
  year={1975},
  organization={Springer}
}

@article{jacobi2010bdnf,
  title={{BDNF and NT-3 increase velocity of activity front propagation in unidimensional hippocampal cultures}},
  author={Jacobi, S. and Soriano, J. and Moses, E.},
  journal={Journal of Neurophysiology},
  volume={104},
  number={6},
  pages={2932--2939},
  year={2010},
  publisher={American Physiological Society, Bethesda, MD}
}

@article{feinerman2005signal,
  title={Signal propagation along unidimensional neuronal networks},
  author={Feinerman, O. and Segal, M. and Moses, E.},
  journal={Journal of Neurophysiology},
  volume={94},
  number={5},
  pages={3406--3416},
  year={2005},
  publisher={American Physiological Society}
}

@article{davis2020spontaneous,
  title={Spontaneous travelling cortical waves gate perception in behaving primates},
  author={Davis, Z. W. and Muller, L. and Martinez-Trujillo, J. and Sejnowski, T. and Reynolds, J. H.},
  journal={Nature},
  volume={587},
  number={7834},
  pages={432--436},
  year={2020},
  publisher={Nature Publishing Group UK, London}
}

@article{menara2022functional,
  title={Functional control of oscillator networks},
  author={Menara, T. and Baggio, G. and Bassett, D. and Pasqualetti, F.},
  journal={Nature Communications},
  volume={13},
  number={1},
  pages={4721},
  year={2022},
  publisher={Nature Publishing Group UK, London}
}

@article{wuster2020spatial,
  title={Spatial correlations in a finite-range Kuramoto model},
  author={W{\"u}ster, S. and Bhavna, R.},
  journal={Physical Review E},
  volume={101},
  number={5},
  pages={052210},
  year={2020},
  publisher={APS}
}

@article {Tass_chaos_2018,
AUTHOR = {Asl, M. M. and Valizadeh, A. and Tass, P. A.},
TITLE = {Propagation delays determine neuronal activity and synaptic connectivity patterns emerging in plastic neuronal networks},
JOURNAL = {Chaos},
VOLUME = {28},
YEAR = {2018},
PAGES = {106308},
}

@article {Khoshkhou_frontiers_2019,
AUTHOR = {Khoshkhou, M. and Montakhab, A.},
TITLE = {Spike-Timing-Dependent Plasticity With Axonal Delay Tunes Networks of Izhikevich Neurons to the Edge of Synchronization Transition With Scale-Free Avalanches},
JOURNAL = {Front. Sys. Neuroscience},
VOLUME = {13},
YEAR = {2019},
PAGES = {73},
}

@article {Gros_phys_rep_2019,
AUTHOR = {Wernecke, H. and Sándor, B. and Gros, C.},
TITLE = {Chaos in time delay systems, an educational review},
JOURNAL = {Physics Reports},
VOLUME = {824},
YEAR = {2019},
PAGES = {1--40},
}

@article {chalk_pnas_2024,
AUTHOR = {Safavia, S. and Chalk, M. and Logothetis, N. K. and Levina, A.},
TITLE = {Signatures of criticality in efficient coding networks},
JOURNAL = {PNAS},
VOLUME = {121},
YEAR = {2024},
PAGES = {e2302730121},
}

@book {Atay_book,
AUTHOR = {Atay, F. M.},
TITLE = {Complex Time-Delay Systems: Theory and Applications},
SERIES = {Understanding Complex Systems},
PUBLISHER = {Springer},
ADDRESS = {New York},
YEAR = {2010},
}

@book {Erneux,
AUTHOR = {Erneux, T.},
TITLE = {Applied Delay Differential Equations},
SERIES = {Surveys and Tutorials in the Applied Mathematical Sciences},
PUBLISHER = {Springer},
ADDRESS = {New York},
YEAR = {2009},
ISBN = {978-0-387-74371-4},
}

@book {Izhikevich,
AUTHOR = {Izhikevich, E. M.},
TITLE = {Dynamical Systems in Neuroscience},
PUBLISHER = {MIT Press},
YEAR = {2007},
}

@article {Gong_prl_2007,
AUTHOR = {Gong, P. and van Leeuwen, C.},
TITLE = {Dynamically Maintained Spike Timing Sequences in Networks of Pulse-Coupled Oscillators with Delays},
JOURNAL = {Phys. Rev. Lett.},
VOLUME = {98},
YEAR = {2007},
PAGES = {048104},
}

@article {Schoell_2019,
AUTHOR = {Nikitin, D. and Omelchenko, I. and Zakharova, A. and Avetyan, M. and Fradkov, A. L. and Schöll, E.},
TITLE = {Complex partial synchronization patterns in networks of delay-coupled neurons},
JOURNAL = {Phil. Trans. Royal Soc. A},
VOLUME = {377},
YEAR = {2019},
PAGES = {20180128},
DOI = {10.1098/rsta.2018.0128},
}

@article {Coombes_2026,
AUTHOR = {Coombes, S. and Thul, R. and Ruschel, S. and Nicks, R.},
TITLE = {Adaptive conduction delays and phase locking in spiking Haken Lighthouse networks},
JOURNAL = {Physics Reports},
VOLUME = {120},
YEAR = {2026},
DOI = {10.1007/s00422-026-01064-2},
}

@article {Prasad_2011,
AUTHOR = {Adhikari, B. M. and Prasad, A. and Dhamala, M.},
TITLE = {Time-delay-induced phase-transition to synchrony in coupled bursting neurons},
JOURNAL = {Chaos},
VOLUME = {21},
YEAR = {2011},
PAGES = {023116},
}

@book {K,
    AUTHOR = {Kato, Tosio},
     TITLE = {Perturbation theory for linear operators},
   EDITION = {Second},
      NOTE = {Grundlehren der Mathematischen Wissenschaften, Band 132},
 PUBLISHER = {Springer-Verlag, Berlin-New York},
      YEAR = {1976},
     PAGES = {xxi+619},
   MRCLASS = {47-XX},
  MRNUMBER = {0407617 (53 \#11389)},
}

@book{kandel1991principles,
  title={Principles of neural science},
  author={Kandel, E. R. and Schwartz, J. H. and Jessell, T. M. and Siegelbaum, S. T. and Hudspeth, A. J.},
  volume={655}
}

@article{kulkarni2025toward,
  title={Toward principles of brain network organization and function},
  author={Kulkarni, S. and Bassett, D. S.},
  journal={Annual Review of Biophysics},
  volume={54},
  number={1},
  pages={353--378},
  year={2025},
  publisher={Annual Reviews}
}

@article{tang2011synchronization,
  title={Synchronization in a chaotic neural network with time delay depending on the spatial distance between neurons},
  author={Tang, G. and Xu, K. and Jiang, L.},
  journal={Physical Review E},
  volume={84},
  number={4},
  pages={046207},
  year={2011},
  publisher={APS}
}

@article{zhu2016effects,
  title={Effects of distance-dependent delay on small-world neuronal networks},
  author={Zhu, J. and Chen, Z. and Liu, X.},
  journal={Physical Review E},
  volume={93},
  number={4},
  pages={042417},
  year={2016},
  publisher={APS}
}

@article{budzinski2023analytical,
  title={Analytical prediction of specific spatiotemporal patterns in nonlinear oscillator networks with distance-dependent time delays},
  author={Budzinski, R. C. and Nguyen, T. T. and Benigno, G. B. and {\DJ}o{\`a}n, J. and Min{\'a}{\v{c}}, J. and Sejnowski, T. J. and Muller, L. E.},
  journal={Physical Review Research},
  volume={5},
  number={1},
  pages={013159},
  year={2023},
  publisher={APS}
}

@article{tumulty2020columnar,
  title={Columnar grouping preserves synchronization in neuronal networks with distance-dependent time delays},
  author={Tumulty, J. S. and Royster, M. and Cruz, L.},
  journal={Physical Review E},
  volume={101},
  number={2},
  pages={022408},
  year={2020},
  publisher={APS}
}

@article{zhang2017ionic,
  title={Ionic mechanisms underlying history-dependence of conduction delay in an unmyelinated axon},
  author={Zhang, Y. and Bucher, D. and Nadim, F.},
  journal={Elife},
  volume={6},
  pages={e25382},
  year={2017},
  publisher={eLife Sciences Publications, Ltd}
}

@article{pajevic2014role,
  title={Role of myelin plasticity in oscillations and synchrony of neuronal activity},
  author={Pajevic, S. and Basser, P. J. and Fields, R. D.},
  journal={Neuroscience},
  volume={276},
  pages={135--147},
  year={2014},
  publisher={Elsevier}
}

@article{boaretto2021role,
  title={The role of individual neuron ion conductances in the synchronization processes of neuron networks},
  author={Boaretto, B. R. R. and Manchein, C. and Prado, T. L. and Lopes, S. R.},
  journal={Neural Networks},
  volume={137},
  pages={97--105},
  year={2021},
  publisher={Elsevier}
}

@article{boaretto2021bistability,
  title={Bistability in the synchronization of identical neurons},
  author={Boaretto, B. R. R. and Budzinski, R. C. and Rossi, K. L. and Manchein, C. and Prado, T. L. and Feudel, U. and Lopes, S. R.},
  journal={Physical Review E},
  volume={104},
  number={2},
  pages={024204},
  year={2021},
  publisher={APS}
}

@article{boaretto2018neuron,
  title={Neuron dynamics variability and anomalous phase synchronization of neural networks},
  author={Boaretto, B. R. R. and Budzinski, R. C. and Prado, T. L. and Kurths, J. and Lopes, S. R.},
  journal={Chaos},
  volume={28},
  number={10},
  year={2018},
  publisher={AIP Publishing}
}

@article{sorrentino2022whole,
  author  = {Sorrentino, P. and Rucco, R. and Baselice, F. and De Micco, R. and Tessitore, A. and Hillebrand, A. and Mandolesi, L. and Breakspear, M. and Gollo, L. L.},
  title   = {Whole-Brain Propagation Delays in Multiple Sclerosis, a Combined Tractography-Magnetoencephalography Study},
  journal = {Journal of Neuroscience},
  year    = {2022},
  doi     = {10.1523/JNEUROSCI.0734-22.2022}
}

@article{bullmore2012economy,
  title={The economy of brain network organization},
  author={Bullmore, Ed and Sporns, Olaf},
  journal={Nature reviews neuroscience},
  volume={13},
  number={5},
  pages={336--349},
  year={2012},
  publisher={Nature Publishing Group UK, London}
}

@article{Douglas2004,
   author = "Douglas, Rodney J. and Martin, Kevan A.C.",
   title = "NEURONAL CIRCUITS OF THE NEOCORTEX", 
   journal= "Annual Review of Neuroscience",
   year = "2004",
   volume = "27",
   number = "Volume 27, 2004",
   pages = "419-451",
   doi = "https://doi.org/10.1146/annurev.neuro.27.070203.144152",
   url = "https://www.annualreviews.org/content/journals/10.1146/annurev.neuro.27.070203.144152",
   publisher = "Annual Reviews",
   issn = "1545-4126",
   type = "Journal Article",
  }

@article{shipp2007structure,
  title={Structure and function of the cerebral cortex},
  author={Shipp, Stewart},
  journal={Current Biology},
  volume={17},
  number={12},
  pages={R443--R449},
  year={2007},
  publisher={Elsevier}
}

@article{miyashita2022operating,
  title={Operating principles of the cerebral cortex as a six-layered network in primates: beyond the classic canonical circuit model},
  author={Miyashita, Yasushi},
  journal={Proceedings of the Japan Academy, Series B},
  volume={98},
  number={3},
  pages={93--111},
  year={2022},
  publisher={The Japan Academy}
}

@article{soriano2023neuronal,
  title={Neuronal cultures: Exploring biophysics, complex systems, and medicine in a dish},
  author={Soriano, Jordi},
  journal={Biophysica},
  volume={3},
  number={1},
  pages={181--202},
  year={2023},
  publisher={MDPI}
}

@article {Priscila2022,
article_type = {journal},
title = {Self-organization of in vitro neuronal assemblies drives to complex network topology},
author = {Antonello, Priscila C and Varley, Thomas F and Beggs, John and Porcionatto, Marimélia and Sporns, Olaf and Faber, Jean},
editor = {Fornito, Alex and Frank, Michael J and Soriano, Jordi},
volume = 11,
year = 2022,
month = {jun},
pub_date = {2022-06-16},
pages = {e74921},
citation = {eLife 2022;11:e74921},
doi = {10.7554/eLife.74921},
url = {https://doi.org/10.7554/eLife.74921},
journal = {eLife},
issn = {2050-084X},
publisher = {eLife Sciences Publications, Ltd},
}

@article{tibau2018neuronal,
  title={Neuronal spatial arrangement shapes effective connectivity traits of in vitro cortical networks},
  author={Tibau, Elisenda and Ludl, Adriaan-Alexander and Ruediger, Sten and Orlandi, Javier G and Soriano, Jordi},
  journal={IEEE Transactions on Network Science and Engineering},
  volume={7},
  number={1},
  pages={435--448},
  year={2018},
  publisher={IEEE}
}

@article{montala2022rich,
  title={Rich dynamics and functional organization on topographically designed neuronal networks in vitro},
  author={Montal{\`a}-Flaquer, Marc and L{\'o}pez-Le{\'o}n, Clara F and Tornero, Daniel and Houben, Akke Mats and Fardet, Tanguy and Monceau, Pascal and Bottani, Samuel and Soriano, Jordi},
  journal={Iscience},
  volume={25},
  number={12},
  year={2022},
  publisher={Elsevier}
}

@article{hernandez2021noise,
  title={Noise-driven amplification mechanisms governing the emergence of coherent extreme events in excitable systems},
  author={Hern{\'a}ndez-Navarro, Llu{\'\i}s and Faci-L{\'a}zaro, Sergio and Orlandi, Javier G and Feudel, Ulrike and G{\'o}mez-Garde{\~n}es, Jes{\'u}s and Soriano, Jordi},
  journal={Physical Review Research},
  volume={3},
  number={2},
  pages={023133},
  year={2021},
  publisher={APS}
}

@article{soriano2008development,
  title={Development of input connections in neural cultures},
  author={Soriano, Jordi and Rodr{\'\i}guez Mart{\'\i}nez, Mar{\'\i}a and Tlusty, Tsvi and Moses, Elisha},
  journal={Proceedings of the National Academy of Sciences},
  volume={105},
  number={37},
  pages={13758--13763},
  year={2008},
  publisher={National Academy of Sciences}
}

@article{houben2025role,
  title={Role of connectivity anisotropies in the dynamics of cultured neuronal networks},
  author={Houben, Akke Mats and Garcia-Ojalvo, Jordi and Soriano, Jordi},
  journal={PLOS Computational Biology},
  volume={21},
  number={11},
  pages={e1012727},
  year={2025},
  publisher={Public Library of Science, San Francisco, CA USA}
}

\end{document}